\documentclass[11pt]{article}

\usepackage{graphicx}
\usepackage{float}
\usepackage[utf8]{inputenc}
\usepackage{amsmath}
\usepackage{amssymb}
\usepackage{tikz-cd}
\usepackage{amsthm}
\usepackage{faktor}
\usepackage{hyperref}
\usepackage[T1]{fontenc}
\usepackage{txfonts}
\usepackage{dsfont}
\usepackage{forest}
\usepackage{listings}
\usepackage{caption}
\usepackage{multicol}
\usepackage{makecell}
\usepackage{booktabs}

\newcommand{\NA}{\ensuremath{-}}

\usepackage{adjustbox}

\usepackage{pgfplots}
\usepackage{xcolor}
\pgfplotsset{compat=1.18}

\definecolor{ourblue}{HTML}{0072B2}
\definecolor{theirorange}{HTML}{D55E00}
\definecolor{neithergray}{HTML}{999999}

\usepackage[
  left=2.5cm,
  right=2.5cm,
  top=2cm,
  bottom=2cm
]{geometry}

\title{A Compact Rooted-Tree ILP Formulation for \\ the Balanced Minimum Evolution Problem}
\author{Brandon Leahy \; \, Pavel Skums}
\date{December 2026}

\begin{document}
\maketitle
\vspace{-2.5em}
\begin{center}
School of Computing\\
University of Connecticut\\
Storrs, CT, USA\\[4pt]
\texttt{brandon.leahy@uconn.edu}\\
\texttt{pavel.skums@uconn.edu}
\end{center}

\begin{abstract}
\noindent Balanced Minimum Evolution (BME) is a distance-based criterion for phylogenetic tree reconstruction whose exact optimization is NP-hard and computationally challenging. We introduce an integer linear programming formulation based on a binary encoding of rooted phylogenetic trees. Each taxon is represented by a root-to-leaf binary path and an attachment depth, allowing distances between pairs of leaves to be expressed in terms of their depths and the depths of their most recent common ancestors. At the same time, although the constraints are defined for rooted trees, the objective function is designed to represent the objective value for the underlying unrooted tree. The resulting model uses $\mathcal{O}(n^2L)$ variables for a prescribed maximum depth $L$, and therefore requires $\mathcal{O}(n^2\log n)$ variables when $L=\mathcal{O}(\log n)$. This improves on a previous unrooted formulation requiring $\mathcal{O}(n^3)$ variables regardless of the tree depth. Computational experiments on noisy additive, Euclidean, and biological data show that the proposed formulation is competitive on smaller instances and outperforms alternative approaches as the number of taxa grows. These results demonstrate that rooted binary encodings offer a compact and effective framework for exact Balanced Minimum Evolution optimization. 
\end{abstract}
\vspace{-1em}

\section{Introduction}
\vspace{-1em}
Phylogenetic reconstruction is a fundamental problem in computational biology, providing a framework for inferring evolutionary relationships among species, genes, and other biological entities. Among the major approaches to phylogenetic inference, distance-based methods reconstruct trees from estimates of pairwise evolutionary divergence and remain attractive because of their computational efficiency, particularly for large collections of taxa \cite{FitchMargoliash1967,SaitouNei1987,KuhnerFelsenstein1994,Gascuel1997}. Classical distance-based approaches include the weighted least-squares method of Fitch and Margoliash \cite{FitchMargoliash1967}, the Neighbor Joining algorithm of Saitou and Nei \cite{SaitouNei1987}, and refinements such as BIONJ \cite{Gascuel1997}. 


Closely related is the Balanced Minimum Evolution (BME) principle, under which the preferred topology provides a balanced fit to the observed pairwise dissimilarities \cite{Pauplin2000,DesperGascuel2002}. The BME model is statistically consistent \cite{DesperGascuel2004}, provides an optimization interpretation of the classical Neighbor Joining criterion, and underlies a number of practical phylogenetic software tools, such as FastME \cite{LefortEtAl2015}. The BME problem has been studied from statistical, combinatorial, polyhedral, and optimization perspectives \cite{FioriniJoret2012,CatanzaroPesentiSapucaiaWolsey,CatanzaroDehaybePesenti2025}, reflecting both its practical relevance and the computational difficulty of finding an optimal BME tree.

Formally, given a set $S$ of $n$ taxa and an $n \times n$ dissimilarity matrix $D$, we consider the problem of constructing a rooted or unrooted phylogenetic tree $T$ that minimizes the objective function
\[
\sum_{1 \le i < j \le n} D_{ij}\, 2^{1-p_{ij}},
\]
where $p_{ij}$ denotes the number of edges on the unique path connecting leaves $i$ and $j$ in $T$. Under this weighting scheme, pairs of taxa separated by shorter paths in the tree contribute more heavily to the objective, whereas pairs separated by longer paths are exponentially down-weighted. We refer to this problem henceforth as the Balanced Minimum Evolution problem \cite{DesperGascuel2004,FioriniJoret2012}.

Although heuristic methods such as Neighbor Joining and FastME provide fast approaches for constructing BME trees for large datasets \cite{GascuelSteel2006,LefortEtAl2015}, their accuracy of finding the optimal solutions is not guaranteed. Thus, exact algorithms are important for finding optimal solutions for small and moderate input sizes, evaluating heuristic performance, and studying the combinatorial structure of the problem. 

In recent studies,  characterizations of unrooted binary trees through their path-length matrices have been used to formulate BME as an integer linear programming (ILP) problem \cite{CatanzaroPesentiSapucaiaWolsey}; this formulation has been subsequently used as the basis for BME matheuristics and computational benchmarks \cite{CatanzaroDehaybePesenti2025}. In these formulations, the optimization variables encode the pairwise path distances $p_{ij}$, from which the underlying unrooted tree can be reconstructed \cite{HakimiYau1965,Buneman1971,CatanzaroPesentiSapucaiaWolsey}. 

By contrast, we develop an ILP formulation based on a rooted-tree representation, yielding a different model whose size depends on an upper bound on the depth of the rooting of the target unrooted phylogeny. In this framework, the constraints are defined for rooted trees, but the objective function is designed to represent the objective value for the underlying unrooted tree. Our ILP formulation uses $\mathcal{O}(n^2L)$ variables, where $n$ is the number of taxa and $L$ is an upper bound on the depth of the rooted tree. If $L=\mathcal{O}(\log n)$, then the formulation requires $\mathcal{O}(n^2\log n)$ variables, compared with $\mathcal{O}(n^3)$ variables regardless of the tree depth for the formulations of \cite{CatanzaroPesentiSapucaiaWolsey,CatanzaroDehaybePesenti2025}. The assumption of logarithmic depth is standard for many practically relevant instances, as it holds for a number of stochastic models of phylogenetic diversification, such as the Yule--Harding model \cite{Devroye1986,DevroyeDoboliRosenbergWagner2025}. 


This reduction in the number of variables can yield substantial computational savings on larger instances. This is particularly important in practice, since exact BME formulations can become computationally demanding at only a few dozen taxa, whereas practical distance-based phylogenetic analyses routinely consider substantially larger datasets \cite{CatanzaroDehaybePesenti2025,LefortEtAl2015}.

\section{Methods}

\subsection{Rooted-Tree Formulation of the BME Problem}

Let $T$ be a binary phylogenetic tree with the leaf set $L(T) = \{1,...,n\}$ representing $n$ taxa. We denote by $d_i$ the depth of a leaf $i\in L(T)$. 
Our formulation is based on the observation that a rooted binary phylogenetic tree $T$ on $n$ taxa with maximum depth $L$ can be encoded by $n$ vectors $s_1,...,s_n \in \{0,1\}^L$. In this representation, coordinates of a vector $s_i$ specify a binary sequence associated with the path from the root to a leaf $i$: at each level, a value of $0$ denotes a traversal to the left child, while a value of $1$ denotes a traversal to the right child. For leaves $i$ with depths $d_i < L$ we set $s_{i,d_i}=\ldots=s_{i,L-1}=0$. Equivalently, $T$ is the prefix tree of binary strings $s_i'=(s_{i,0},\ldots,s_{i,d_i-1})$. Figure~\ref{fig:rooted-tree-matrix} illustrates a rooted tree and its vector representation.

\begin{figure}[htbp]
    \centering

    \begin{tabular}{@{}c@{\hspace{2em}}c@{}}
        \begin{forest}
        for tree={
            draw,
            circle,
            minimum size=1em,
            inner sep=0.7pt,
            s sep=5mm,
            l sep=7mm
        }
        [,
            [{$s_1$}, fill=black, text=white]
            [,
                [{$s_2$}, fill=black, text=white]
                [,
                    [{$s_3$}, fill=black, text=white]
                    [{$s_4$}, fill=black, text=white]
                ]
            ]
        ]
        \end{forest}
        & \;\;
        \raisebox{3em}{$\displaystyle
            S =
            \begin{pmatrix}
                0 & 0 & 0 \\
                1 & 0 & 0 \\
                1 & 1 & 0 \\
                1 & 1 & 1 
            \end{pmatrix}
        $}
        \\[0.5em]
        (a) & \;\; (b)
    \end{tabular}

    \caption{(a) A rooted tree $T$.
    (b) The corresponding induced matrix $S$. In this example, $L=3$. The original path to $s_1$ is described by $(0)$, which is extended to $(000)$ by appending two zeros. Similarly, the path to $s_2$ is described by $(10)$, which is extended to $(100)$ by appending the zero coordinate. The paths to $s_3$ and $s_4$ already have length $L$ and require no extension.}
    \label{fig:rooted-tree-matrix}
\end{figure}


For $s_i,s_j \in \{0,1\}^L$, let $s_i \oplus s_j$ denote their bitwise sum modulo $2$. We define $\nu_2(s_i)$ to be the index of the first nonzero entry of the vector $s_i = (s_{i0},...,s_{iL-1})$. For instance, if $s_1=(0,0,1)$, then $\nu_2(s_1)=2$. For the all-zero vector, $\nu_2(0) = \infty$. In particular, the quantity $\nu_2(s_i \oplus s_j)$ identifies the depth at which the paths corresponding to $s_i$ and $s_j$ first diverge, i.e., the depth of their lowest common ancestor in $T$. Furthermore, for all distinct $i,j \in S$, we have

\[
\nu_2(s_i \oplus s_j) < \min\bigl(d(s_i),\, d(s_j)\bigr),
\]

Under this representation, the path distance $p_{ij}$ between taxa $i$ and $j$ in the rooted tree $T$ is given by
\[
p_{ij} = d(s_i) + d(s_j) - 2\,\nu_2(s_i \oplus s_j),
\]
which follows from the standard characterization of tree distances via depths and least common ancestors.

Because the leaf encodings form a prefix-free binary code, their depths satisfy the Kraft inequality. Requiring equality,
\[
\sum_{i=1}^n 2^{-d(s_i)} = 1,
\]
makes the code complete and corresponds to filling a full rooted binary tree \cite{McMillan1956}.

Objective of the Rooted Encoding Formulation is therefore to determine a collection of $n$ pairs
$\bigl(s_i,d(s_i)\bigr)$, where $s_i \in \{0,1\}^L$ and
$d(s_i) \in \{1,\dots,L\}$, subject to the constraints
\[
\sum_{i=1}^n 2^{-d(s_i)} = 1 \,\,\, \text{and} \,\,\, 
\nu_2(s_i \oplus s_j) < \min\bigl(d(s_i),\, d(s_j)\bigr)
\]
for all $1 \le i < j \le n$. Among all such feasible representations, we seek one that minimizes the
Balanced Minimum Evolution objective
\[
\sum_{1 \le i<j \le n} D_{ij}\, 2^{1-p_{ij}},
\]
with $D_{ij}$ the given dissimilarity matrix and where the path distance between taxa $i$ and $j$ is given by \cite{Buneman1971,BandeltDress1992}
\[
p_{ij} = d(s_i) + d(s_j) - 2\,\nu_2(s_i \oplus s_j).
\]

\subsection{Integer Linear Programming Formulation}
\vspace{-1 em}
We now present the integer linear programming formulation of the problem.
\[
\begin{matrix}
   \min & \sum_{i<j} \sum_{r=1}^{2L} D_{ij}\,2^{1-r} \, c^{ij}_r & & \hspace{2em} (1)  \\[2pt]
    \text{s.t.} & & & \\[2pt]
    & \sum_{i=1}^{n} \sum_{k=1}^{L} 2^{-k} b^i_k = 1 & & \hspace{2em} (1a) \\[12pt]
    & \sum_{k=1}^{L} b^i_k = 1, \;\; d_i = \sum_{k=1}^{L} k\, b^i_k & \hspace{2em} 1 \leq i \leq n & \hspace{2em} (1b) \\[12pt]
    & \begin{matrix}
        z^{ij}_{\ell} \ge s^i_{\ell} - s^j_{\ell}, \;\; z^{ij}_{\ell} \ge s^j_{\ell} - s^i_{\ell} \\[2pt]
         z^{ij}_{\ell} \le s^i_{\ell} + s^j_{\ell}, \;\; z^{ij}_{\ell} \le 2 - (s^i_{\ell} + s^j_{\ell}) 
    \end{matrix} & \hspace{2em} 1 \leq i < j \leq n, \;\; 0 \leq \ell\leq L-1 & \hspace{2em} (1c) \\[20pt]
    & \sum_{\ell = 0}^{L-1} z^{ij}_{\ell} \ge 1 & \hspace{2em} 1 \leq i < j \leq n & \hspace{2em} (1d) \\[12pt]
    & x^{ij}_0 = y^{ij}_0 = z^{ij}_0 & \hspace{2em} 1 \leq i < j \leq n & \hspace{2em} (1e) \\[12pt]
    & \begin{matrix}
        x^{ij}_{\ell} \ge x^{ij}_{\ell - 1}, \;\; x^{ij}_{\ell} \ge z^{ij}_{\ell}, \\[2pt]
        x^{ij}_{\ell} \le x^{ij}_{\ell - 1} + z^{ij}_{\ell}
    \end{matrix} & \hspace{2em} 1 \leq i < j \leq n, \;\; 1 \leq \ell\leq L-1 & \hspace{2em} (1f) \\[20pt]
    & \begin{matrix}
        y^{ij}_{\ell} \le z^{ij}_{\ell}, \;\; y^{ij}_{\ell} \le 1 - x^{ij}_{\ell - 1}, \\[2pt]
        y^{ij}_{\ell} \ge z^{ij}_{\ell} - x^{ij}_{\ell - 1}
    \end{matrix} & \hspace{2em} 1 \leq i < j \leq n, \;\; 1 \leq \ell\leq L-1 & \hspace{2em} (1g) \\[20pt]
    & \sum_{\ell = 0}^{L-1} \ell \, y^{ij}_{\ell} \le d_i - 1, \;\; \sum_{\ell = 0}^{L-1} \ell \, y^{ij}_{\ell} \le d_j - 1 & \hspace{2em} 1 \leq i < j \leq n & \hspace{2em} (1h) \\[12pt]
    & \sum_{r=1}^{2L} c^{ij}_r = 1 & \hspace{2em} 1 \leq i < j \leq n & \hspace{2em} (1i) \\[12pt]
    &  \sum_{r=1}^{2L} r\, c^{ij}_r = d_i + d_j - 2 \sum_{\ell = 0}^{L-1} \ell \, y^{ij}_{\ell} \, - y^{ij}_0 & \hspace{2em} 1 \leq i < j \leq n & \hspace{2em} (1j) \\[12pt]
    & \begin{matrix}
        d_i \in \{1,\dots,L\}, \\[2pt]
        s^i_{\ell}, z^{ij}_{\ell}, x^{ij}_{\ell}, y^{ij}_{\ell}, b^i_{k}, c^{ij}_r \in \{0,1\}
    \end{matrix} & \hspace{2em} 
    \begin{matrix}
        1 \leq i < j \leq n, \;\; 0 \leq \ell\leq L-1 \\
        1 \leq k \leq L, \;\; 1 \leq r \leq 2L
    \end{matrix}
    & \hspace{2em} (1k) \\
\end{matrix}
\]

This formulation uses $\mathcal{O}(n^2L)$ variables, which becomes $O(n^2\log(n))$ if $L = O(\log(n))$. 

The variables $s_{\ell}^i$ encode the binary strings
$s_i=(s_0^i,\ldots,s_{L-1}^i)$ representing each taxon, while
$d_i$ denotes its attachment depth in the rooted tree. 

The variables $b_k^i$, along with constraints $(1b)$, linearize the Kraft normalization condition
\[
\sum_{i=1}^{n}2^{-d_i}=1
\]
by ensuring that exactly one depth is selected for each taxon, and forcing
\[
2^{-d_i}
=
\sum_{k=1}^{L}2^{-k}b_k^i,
\]
allowing us to write the linear constraint $(1a)$. For instance, in the example of figure~\ref{fig:rooted-tree-matrix}, we have $L=3$ while taxon $s_2$ takes $d_2=2$ and $b^2=(010)$. 

The variables $z_{\ell}^{ij}$, along with constraints $(1c)$, represent the bitwise exclusive-or of two strings. That is, the constraints enforce
\[
z_{\ell}^{ij}=s_{\ell}^i\oplus s_{\ell}^j,
\]
while constraint $(1d)$ ensures that distinct taxa receive distinct binary encodings.

The auxiliary variables $x_{\ell}^{ij}$ and $y_{\ell}^{ij}$, along with constraints $(1e)$, $(1f)$, and $(1g)$, allow us to compute the first position at which two binary strings differ. Specifically, these constraints ensure that
$x_{\ell}^{ij}$ is the logical OR of $z_0^{ij},\ldots,z_{\ell}^{ij}$ while  $y_{\ell}^{ij}=1$ if and only if $\ell$ is the first position at which $s_i$ and
$s_j$ differ. Hence
\[
\nu_2(s_i\oplus s_j)
=
\sum_{\ell = 0}^{L-1}\ell \,y_{\ell}^{ij}.
\]

Thus, the variables $x_{\ell}^{ij}$ indicate whether a disagreement has occurred in one of the first $\ell +1$ positions, while $y_{\ell}^{ij}$ identifies the first disagreement. For example, in Figure~\ref{fig:rooted-tree-matrix}, note that $z^{2,3}=(010)$, so the constraints force $x^{2,3}=(011)$ and $y^{2,3}=(010)$.

To ensure that neither taxon is an ancestor of the other, we impose
\[
\nu_2(s_i\oplus s_j)<d_i,
\qquad
\nu_2(s_i\oplus s_j)<d_j,
\]
giving constraint $(1h)$. 

Denote by $p_{ij}$ the path distance between taxa $i$ and $j$. The variables $c_r^{ij}$, along with constraints $(1i)$ and $(1j)$, allow us to write 
\[
p_{ij}
=
d_i+d_j-2\nu_2(s_i\oplus s_j),
\]
as 
\[
p_{ij}
=
\sum_{r=1}^{2L}r\,c_r^{ij}.
\]
For example, in Figure~\ref{fig:rooted-tree-matrix},
we have $L=3$ and $p_{2,3}=3$, so
$c^{2,3}=(001000)$. It follows that
\[
D_{ij}2^{-p_{ij}+1}
=
\sum_{r=1}^{2L}
D_{ij}\,2^{1-r}c_r^{ij},
\]
which allows us to write the BME objective as equation $(1)$.

Observe the additional term $-y^{ij}_0$ in constraint $(1j)$,
which accounts for the distinction between rooted and unrooted
path distances. When the paths to taxa $i$ and $j$ diverge at
the root, we have $y^{ij}_0=1$. Suppressing the root to obtain
the corresponding unrooted binary tree reduces the path
distance between these taxa by exactly one. Conversely, when
$y^{ij}_0=0$, the path connecting the two taxa does not pass
through the root and its length remains unchanged. Thus,
although the constraints encode a rooted binary tree, the
variables $c_r^{ij}$ encode the path distances in the
corresponding unrooted tree. This adjustment ensures that
the objective function represents the unrooted BME criterion,
allowing for direct comparison with existing ILP formulations
of the unrooted BME problem.

\section{Results}

We compare the proposed rooted encoding (RE) formulation with the path-length (PL) formulation of \cite{CatanzaroPesentiSapucaiaWolsey} on noisy additive, Euclidean, and biological dissimilarity matrices. All experiments were conducted on a workstation running Ubuntu 22.04 LTS with two Intel Xeon Platinum 8268 processors (2.90 GHz, 48 physical cores in total) and 251 GiB of RAM. Both formulations were implemented in Python 3.11 and solved using Gurobi Optimizer 10.0.2.

For each instance size we prescribe a maximum rooted depth $L$ and set the maximum unrooted diameter in the PL formulation to $R=2L-1$, aligning the structural restrictions imposed by the two formulations. We compare the best feasible BME objective values obtained within identical time limits. A dash denotes that no feasible solution was found within the allotted time; it does not establish infeasibility.

\subsection{Noisy Additive Instances}

\begin{table}[tb]
\caption{Objective values for synthetic instances. RE and PL denote rooted encoding and path-length formulations, respectively. Values are rounded to five decimal places; a dash indicates no feasible solution within the time limit. Runtime limits of 1, 5, and 12 hours are imposed for instances of size $n=20,30,$ and $40$, respectively.}
\label{tab:synthetic}
\centering
\small
\begin{tabular}{cc@{\hspace{1.5em}}cc@{\hspace{1.5em}}cc}
\toprule
& & \multicolumn{2}{c}{Noisy additive} & \multicolumn{2}{c}{Euclidean}\\
\cmidrule(lr){3-4}\cmidrule(lr){5-6}
$n$ & Run & RE & PL & RE & PL\\
\midrule
20 & 1 & 79.64844 & 77.24609 & 6.90479 & 6.79417 \\
20 & 2 & 80.40625 & 79.68359 & 6.60906 & 6.47365 \\
20 & 3 & 80.96094 & 78.51562 & 7.19413 & 6.87336 \\
20 & 4 & 76.00391 & 76.52734 & 6.57328 & 6.22882 \\
20 & 5 & 78.78906 & 78.35156 & 6.25296 & 6.12446 \\
\midrule
30 & 1 & 129.69727 & 126.46973 & 8.72747 & \NA \\
30 & 2 & 136.97168 & 134.50586 & 8.69789 & 11.31741 \\
30 & 3 & 126.95508 & 126.95508 & 8.18930 & 8.13546 \\
30 & 4 & 122.65234 & 120.03320 & 8.59338 & \NA \\
30 & 5 & 125.46582 & 124.04883 & 8.68142 & 9.84730 \\
\midrule
40 & 1 & 199.41895 & \NA & 12.90446 & \NA \\
40 & 2 & \NA & \NA & 12.25458 & \NA \\
40 & 3 & 178.59863 & \NA & 13.79499 & \NA \\
40 & 4 & \NA & \NA & 11.62408 & \NA \\
40 & 5 & 181.89160 & \NA & 12.05286 & \NA \\
\bottomrule
\end{tabular}
\end{table}

We generate random binary phylogenetic trees using a coalescent procedure and compute their unrooted path-distance matrices $P_u$ by suppressing the root. The resulting matrices are additive tree metrics satisfying the four-point condition \cite{Buneman1971,BandeltDress1992}. To model noise in observed biological dissimilarities, we perturb each off-diagonal entry by an independently sampled integer $\varepsilon_{ij}$ in the interval $[0,9]$, setting
\[
D_{ij}=D_{ji}=(P_u)_{ij}+\varepsilon_{ij},\qquad i<j,
\]
with zero diagonal entries.

We generate five instances for each of $n=20,30,40$, using $L=5,6,6$ and runtime limits of one, five, and twelve hours, respectively. Table~\ref{tab:synthetic} reports the objective values. For $n=20$ and $n=30$, the PL formulation generally obtains slightly better solutions. At $n=40$, the RE formulation obtains feasible solutions in three of five trials, whereas the PL formulation obtains none.

\subsection{Euclidean Distance Instances}

We repeat the synthetic experiments using dissimilarity matrices derived from points sampled uniformly from the three-dimensional unit ball. Generic Euclidean distance matrices do not satisfy the four-point condition, providing a test on nonadditive input. All other experimental parameters remain unchanged.

As shown in Table~\ref{tab:synthetic}, the RE formulation obtains slightly higher objective values for $n=20$ but outperforms the PL formulation in four of five trials for $n=30$, including trials where only RE obtains a feasible solution. For $n=40$, RE obtains feasible solutions in all five trials, while PL obtains none.

\subsection{Phylobench Instances}

We evaluate both formulations on 60 biological instances selected at random from Phylobench \cite{phylobench}, with 20 instances for each of $n=15,30,45$. We use $L=5,6,6$, respectively, and runtime limits of one, five, and fourteen hours. The objective values are reported in Table~\ref{tab:phylobench}.

For $n=15$, the formulations obtain comparable objective values, with PL generally performing slightly better. For $n=30$, RE outperforms PL in 16 of 20 trials. For $n=45$, RE obtains feasible solutions in 14 of 20 trials, while PL obtains no feasible solution within the allotted time in any trial.

\begin{table}[tb]
\caption{Objective values for Phylobench instances. RE and PL denote rooted encoding and path-length formulations. Values are rounded to five decimal places; a dash indicates no feasible solution within the time limit. Runtime limits of 1, 5, and 14 hours are imposed for instances of size $n=15,30,$ and $45$, respectively.}
\label{tab:phylobench}
\centering
\small
\setlength{\tabcolsep}{2pt}
\begin{tabular}{ccc@{\hspace{1.5em}}ccc@{\hspace{1.5em}}ccc}
\toprule
\multicolumn{3}{c}{$n=15$} & \multicolumn{3}{c}{$n=30$} & \multicolumn{3}{c}{$n=45$}\\
\cmidrule(lr){1-3}\cmidrule(lr){4-6}\cmidrule(lr){7-9}
Instance & RE & PL & Instance & RE & PL & Instance & RE & PL\\
\midrule
$D_{1}$ & 5.09239 & 5.07041 & $D_1$ & 4.12447 & 4.41359 & $D_1$ & 7.28198 & \NA \\
$D_{2}$ & 2.27785 & 2.27785 & $D_{2}$ & 10.35850 & 10.12337 & $D_{2}$ & 22.13800 & \NA \\
$D_{3}$ & 5.72079 & 5.68647 & $D_{3}$ & 9.22080 & 9.57168 & $D_{3}$ & 5.76392 & \NA \\
$D_{4}$ & 4.09004 & 4.09004 & $D_{4}$ & 12.80105 & 13.26397 & $D_{4}$ & 12.09106 & \NA \\
$D_{5}$ & 2.79512 & 2.76479 & $D_{5}$ & 12.31856 & 13.20072 & $D_{5}$ & \NA & \NA \\
$D_{6}$ & 5.07876 & 5.04511 & $D_{6}$ & 3.22190 & 4.41565 & $D_{6}$ & \NA & \NA \\
$D_{7}$ & 2.01380 & 2.01318 & $D_{7}$ & 10.11028 & 10.84826 & $D_{7}$ & 16.51150 & \NA \\
$D_{8}$ & 0.90313 & 0.90313 & $D_{8}$ & 7.53907 & 7.61183 & $D_{8}$ & 4.76346 & \NA \\
$D_{9}$ & 1.42715 & 1.42715 & $D_{9}$ & 3.72602 & 4.03841 & $D_{9}$ & \NA & \NA \\
$D_{10}$ & 2.90558 & 2.90558 & $D_{10}$ & 1.85895 & 1.99186 & $D_{10}$ & \NA & \NA \\
$D_{11}$ & 1.69797 & 1.69797 & $D_{11}$ & 4.81691 & 4.64482 & $D_{11}$ & 12.72327 & \NA \\
$D_{12}$ & 6.59116 & 6.45697 & $D_{12}$ & 2.33875 & \NA & $D_{12}$ & 20.84201 & \NA \\
$D_{13}$ & 5.95816 & 5.91138 & $D_{13}$ & 8.38116 & 8.46008 & $D_{13}$ & 8.22944 & \NA \\
$D_{14}$ & 6.13437 & 6.03670 & $D_{14}$ & 4.38911 & \NA & $D_{14}$ & 13.95620 & \NA \\
$D_{15}$ & 2.49445 & 2.49445 & $D_{15}$ & 11.47553 & 13.21680 & $D_{15}$ & 18.21914 & \NA \\
$D_{16}$ & 4.15369 & 4.11367 & $D_{16}$ & 10.44413 & 10.33679 & $D_{16}$ & 11.39112 & \NA \\
$D_{17}$ & 10.10970 & 10.01093 & $D_{17}$ & 12.95832 & \NA & $D_{17}$ & 9.05880 & \NA \\
$D_{18}$ & 1.45119 & 1.44883 & $D_{18}$ & 8.46688 & 8.60407 & $D_{18}$ & \NA & \NA \\
$D_{19}$ & 1.81528 & 1.81115 & $D_{19}$ & 3.41657 & \NA & $D_{19}$ & \NA & \NA \\
$D_{20}$ & 3.60950 & 3.59921 & $D_{20}$ & \NA & 5.72031 & $D_{20}$ & 12.95319 & \NA \\
\bottomrule
\end{tabular}
\end{table}

\section{Discussion}

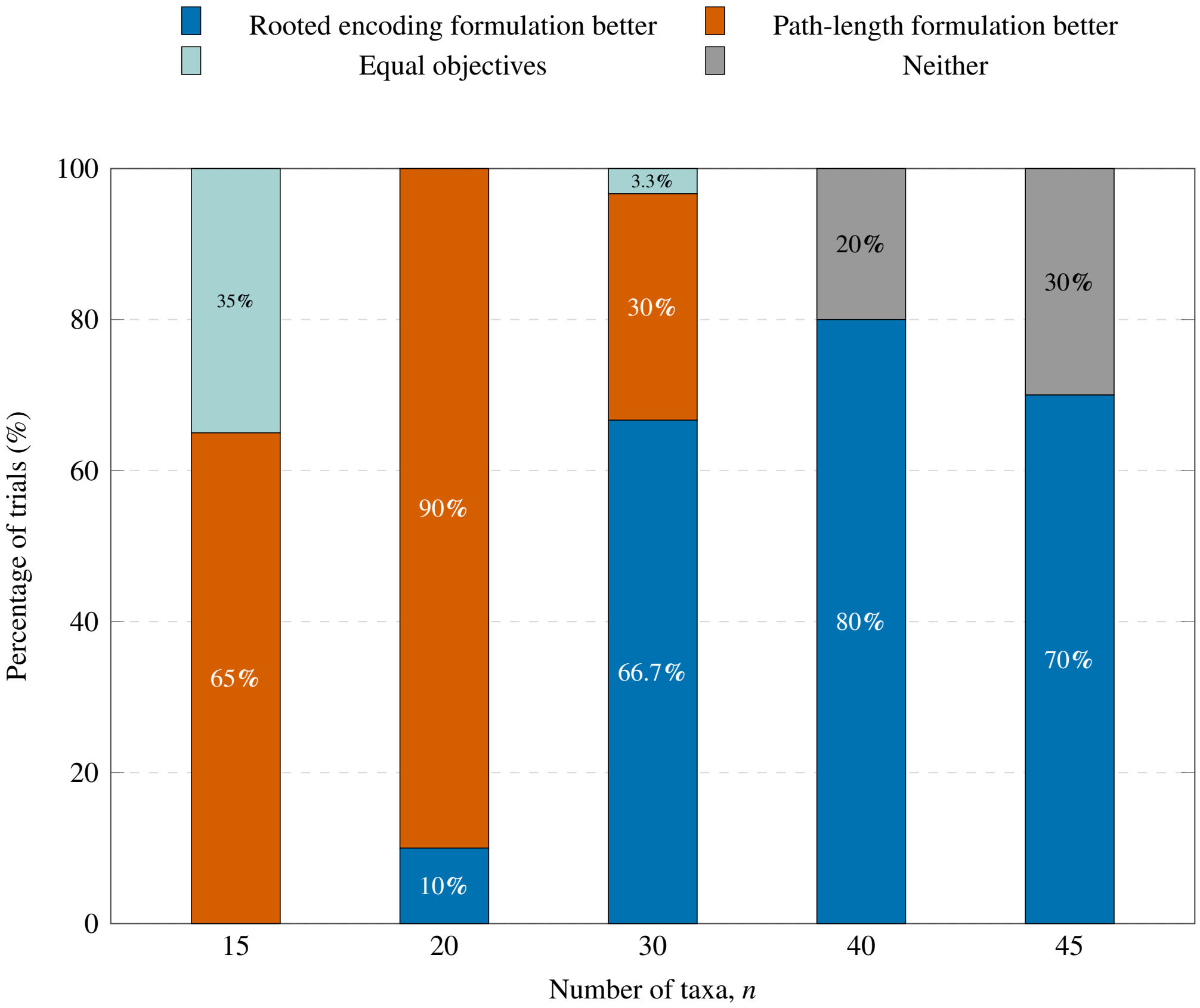
\begin{figure}[tb]
\caption{
        Comparison of ILP performance as a function of instance
        size. A formulation is classified as better when it
        obtains a strictly smaller objective value within the
        prescribed time limit. If only one formulation obtains
        a feasible solution value, that formulation is classified
        as better. If both formulations obtain the same objective
        value, the trial is classified as ``Equal objectives.''
        If neither formulation obtains a feasible solution value,
        the trial is classified as ``Neither.'' Results are
        aggregated across all tested instance families for each
        instance size. The numbers of trials for
        $n=15,20,30,40,$ and $45$ are $20$, $10$, $30$, $10$,
        and $20$, respectively.
    }
    \centering
    \begin{tikzpicture}
        \begin{axis}[
            ybar stacked,
            bar width=28pt,
            width=0.82\textwidth,
            height=0.60\textwidth,
            symbolic x coords={15,20,30,40,45},
            xtick=data,
            xlabel={Number of taxa, $n$},
            ylabel={Percentage of trials (\%)},
            ymin=0,
            ymax=100,
            ytick={0,20,40,60,80,100},
            ymajorgrids=true,
            grid style={dashed,gray!30},
            axis line style={black!70},
            tick style={black!70},
            legend style={
                at={(0.5,1.10)},
                anchor=south,
                legend columns=2,
                column sep=1.2em,
                draw=none,
                font=\footnotesize
            },
            enlarge x limits=0.15,
            tick label style={font=\footnotesize},
            label style={font=\footnotesize},
            clip=false,
            stacked ignores zero=true,
            %
            nodes near coords={
                \pgfmathprintnumber[
                    fixed,
                    precision=1
                ]{\pgfplotspointmeta}\%
            },
            nodes near coords style={
                font=\scriptsize\bfseries,
                inner sep=0pt
            }
        ]

        \addplot[
            fill=ourblue,
            draw=black,
            line width=0.3pt,
            nodes near coords style={
                text=white
            }
        ] coordinates {
            (15,0)
            (20,10)
            (30,66.6667)
            (40,80)
            (45,70)
        };

        \addplot[
            fill=theirorange,
            draw=black,
            line width=0.3pt,
            nodes near coords style={
                text=white
            }
        ] coordinates {
            (15,65)
            (20,90)
            (30,30)
            (40,0)
            (45,0)
        };

        \addplot[
            fill=teal!35,
            draw=black,
            line width=0.3pt,
            nodes near coords style={
                text=black,
                font=\tiny\bfseries
            }
        ] coordinates {
            (15,35)
            (20,0)
            (30,3.3333)
            (40,0)
            (45,0)
        };

        \addplot[
            fill=neithergray,
            draw=black,
            line width=0.3pt,
            nodes near coords style={
                text=black
            }
        ] coordinates {
            (15,0)
            (20,0)
            (30,0)
            (40,20)
            (45,30)
        };

        \legend{
            Rooted encoding formulation better,
            Path-length formulation better,
            Equal objectives,
            Neither
        }

        \end{axis}
    \end{tikzpicture}

    \label{fig:ilp_success_rate}
\end{figure}

The results indicate that the proposed rooted-tree formulation provides a viable alternative to existing ILP approaches \cite{CatanzaroEtAl2012,CatanzaroPesentiSapucaiaWolsey} for the Balanced Minimum Evolution problem. On smaller instances, the path-length formulation generally obtains solutions of higher quality. As the number of taxa increases, however, the rooted encoding tends to provide better solutions within the prescribed computational limits. This is particularly pronounced for the 40- and 45-taxon instances: RE obtains feasible solutions in 22 of 30 trials, while PL obtains none. Fig.~\ref{fig:ilp_success_rate} summarizes the relative performance across instance sizes.

A principal advantage of the proposed model is its compact representation of tree structure. Rather than representing the complete path-distance matrix directly, the model assigns each taxon a binary root-to-leaf encoding and an attachment depth. Pairwise distances are derived from these variables through the depth of the lowest common ancestor. Under a logarithmic depth bound, the number of variables decreases from $\mathcal{O}(n^3)$ to $\mathcal{O}(n^2\log n)$. The experiments suggest that this reduction becomes increasingly consequential as the instance size grows.

The depth bound $L$ nevertheless imposes a structural restriction. Although small values of $L$ reduce the size of the ILP, an insufficient depth bound may exclude tree topologies that are optimal for a given dissimilarity matrix. In the worst case, a linear depth bound may be required, recovering the cubic variable count. The computational benefits must therefore be considered alongside the structural assumptions imposed by the selected depth bound.

The experiments further suggest that the proposed formulation is applicable beyond instances whose dissimilarity matrices closely approximate tree metrics. While the present comparison concerns feasible objective values obtained under fixed runtime limits rather than certificates of global optimality, the results on synthetic and biological data demonstrate the potential of rooted binary encodings for improving the computational tractability of BME. Future work may focus on strengthening the linear programming relaxation and selecting depth bounds without excluding optimal tree topologies.

\section{Code availability} The method's implementation is available at \cite{Rooted-ILP-Script} \\ \url{https://github.com/Brandon-GW-Leahy/Rooted-ILP-for-BME}. 

\bibliographystyle{plain}
\bibliography{references}

\end{document}